\documentclass[12pt]{article}
\usepackage{amsfonts,color}
\usepackage{graphicx,verbatim}
\usepackage{amsmath,amssymb,amsthm}
\usepackage{amssymb}
\usepackage{mathtools}
\usepackage{mathrsfs}
\usepackage[english]{babel}
\usepackage[latin1]{inputenc}
\definecolor{DarkBlue}{rgb}{0.1,0,0.55}
\definecolor{DarkRed}{rgb}{0.8,0.1,0.1}

\usepackage[height=10in, width=7in]{geometry}

\numberwithin{equation}{section}
\newcommand{\be}{\begin{equation}}
\newcommand{\ee}{\end{equation}}
\newcommand{\bea}{\begin{eqnarray}}
\newcommand{\eea}{\end{eqnarray}}
\newcommand{\ba}{\begin{array}}
\newcommand{\ea}{\end{array}}
\newcommand{\rf}[1] {(\ref{#1})}

\usepackage{times}

\title{Higher-Order Extensions of Weakly Viscous Dysthe Theory: The Complete Fifth-Order Equation and Nonlinear Mean-Flow Interactions}

\author{C.M. Schober and A. Islas\\
University of Central Florida}
\date{}
\begin{document}

  \maketitle
  \begin{abstract}

    We derive a complete fifth-order extension of the weakly viscous Dysthe equation
    (vDysthe5) for narrowband deep-water waves by extending the Carter-Govan multiple-scales analysis within the Dias-Dyachenko-Zakharov (DDZ) potential-flow formulation. This derivation determines the first correction to the induced mean flow and yields higher-order dispersive, nonlinear, and viscous terms, together with new derivative-dependent nonlocal interactions involving intensity curvature, envelope gradients, and phase-current effects.  Numerical comparisons between the Dysthe equation and its complete inviscid fifth-order extension show close agreement for moderate nonlinear focusing, whereas appreciable differences in the first focusing amplitude arise in the strongly focusing regime.
    The induced mean-flow interaction is a central feature of the Dysthe equation, and the phenomenological introduction of nonlinear damping through the nonlocal mean-flow term has shown promise in modeling permanent frequency downshift. We therefore also investigate whether this prescribed correction can  arise within the DDZ weak-viscosity framework. Under the scaling $\bar\nu=\epsilon^2\nu$, the  fifth-order calculation excludes indirect generation of this correction, while a targeted
    sixth-order calculation yields  a dissipative contribution with the requisite nonlocal operator structure. 
  \end{abstract}
  \section{Introduction}

 Multiple-scales expansions of weakly nonlinear, narrowband deep-water waves yield the cubic nonlinear Schr\"odinger (NLS) equation at leading modulation order, describing the Benjamin-Feir instability of a uniform Stokes wavetrain \cite{Z1968, HO1972,BF1967}. Dysthe's fourth-order extension introduces higher-order dispersive and nonlinear corrections, including the nonlocal interaction with the induced mean flow \cite{D1979}. In his analysis of modulational stability, Dysthe found that the mean-flow contribution, rather than the additional higher-order dispersive terms, was primarily responsible for the changes in stability predictions relative to NLS theory. This observation provides a mathematical motivation for deriving a complete fifth-order extension of the weakly viscous Dysthe equation, including the higher-order interactions between the carrier wave and the induced mean flow.

The Dysthe equation provides an improved description of modulated deep-water wave groups, capturing complex long-time dynamics associated with modulational instability observed in laboratory experiments \cite{LM1985,DTKS2003,AHHS2001}. However, its approximately recurrent dynamics do not account for permanent frequency downshift, an irreversible shift in spectral dominance toward lower frequencies observed in experiments  \cite{LYRF1977,J1983,LM1985}. Modulational instability can also produce strongly focused wave groups, including rogue waves \cite{DKM2008}, making the accurate description of nonlinear wave evolution and spectral changes particularly important.

This limitation has motivated several dissipative extensions of Dysthe theory. Of particular interest is nonlinear mean-flow damping, in which  an imaginary correction proportional to $i\beta u\mathcal H[(|u|^2)_x]$ is introduced into the nonlocal mean-flow interaction \cite{KO1995,IS2011}.
Here $\mathcal H$ denotes the Hilbert transform and $\beta$ characterizes the nonlinear damping. This modification introduces dissipation through the induced mean-flow interaction, particularly during episodes of strong modulation.

This correction was introduced phenomenologically to investigate whether such dissipation could account for permanent frequency downshift, rather than being derived from the governing water-wave equations. The resulting model reproduces permanent frequency downshift  \cite{IS2011} and has performed well in comparisons with laboratory measurements. In particular, Carter, Henderson, and Butterfield \cite{CHB2019} identified the nonlinear mean-flow-damped and viscous Dysthe models as among the most successful in describing the measured spectral mean and peak.

More recent work has demonstrated that nonlinear mean-flow damping also has
distinctive effects on the organization of nonlinear wave dynamics.
In a recent study \cite{SI2025}, we  showed that this form of damping suppresses disordered multimode evolution and promotes persistent, spectrally coherent soliton-like states from which sharply localized rogue waves emerge.
These coherent states are accompanied by a persistently organized Floquet spectrum, while rogue-wave events are closely associated with the onset of permanent frequency downshift.

Earlier studies have also considered dissipation acting through the carrier-induced mean flow. Fabrikant \cite{F1984}  coupled the carrier envelope to a dissipative low-frequency mode, while Uchiyama and Kawahara \cite{UK1994} introduced a related correction in a higher-order NLS model that produces irreversible spectral downshift. These approaches involve local nonlinear derivative terms rather than the nonlocal Hilbert-transform mean-flow interaction considered here. Carter and Govan \cite{CG2016}  subsequently derived a viscous Dysthe equation from the weak-viscosity formulation of Dias, Dyachenko, and Zakharov (DDZ) \cite{DDZ2008}, obtaining frequency downshift through systematically derived viscous
terms. Other forced and damped higher-order NLS formulations have examined the effects of wind forcing and viscous damping on modulational instability and spectral shifts \cite{AEBK2018}, as well as the influence of frequency-dependent dissipation on nonlinear wave evolution \cite{HKAP2025}. These studies do not introduce the specific complex modification of the nonlocal mean-flow interaction considered here.

The agreement of the nonlinear mean-flow damping model with laboratory measurements, together with the distinctive coherent dynamics it produces, suggests that the manner in which dissipation enters an envelope equation can be important. These findings motivate a systematic higher-order extension of weakly viscous Dysthe theory.

Within the DDZ/Carter-Govan framework, our principal objective is to derive the complete fifth-order extension of the weakly viscous Dysthe equation, which we denote by vDysthe5. The resulting equation incorporates  higher-order local corrections together with  new derivative-dependent nonlocal interactions arising from the first correction to the induced mean flow and its coupling to the carrier.

  To illustrate the dynamical significance of the fifth-order corrections, we compare numerical solutions of the Dysthe equation and the inviscid limit of vDysthe5, which we denote by Dysthe5. For moderately focusing initial data, the two models predict nearly identical first focusing amplitudes, whereas appreciable differences arise in the strongly focusing regime. These comparisons demonstrate that the combined fifth-order corrections can significantly influence the development of strongly focused wave groups.

 A second objective is to determine whether higher-order viscous interactions generate the prescribed complex mean-flow damping correction. Under the weak-viscosity scaling
$\bar\nu = \epsilon^2 \nu$,
  order counting places the first direct viscous correction to the fourth-order Dysthe mean-flow interaction at sixth order. This observation does not, however, exclude an indirect contribution at fifth order.  Viscosity already enters
  the lower-order envelope dynamics and harmonic corrections, and these quantities participate in the nonlinear interactions contributing to the fifth-order first-harmonic solvability condition.
  It is therefore necessary to determine whether these interactions
can generate a term proportional to
$
i\nu A\bar{\phi}_X^{(0)},
$
or equivalently, $i\nu A\mathcal{H}[(|A|^2)_X]$.
The complete fifth-order calculation establishes that no such contribution arises within  the DDZ framework.

At sixth order, a targeted calculation of the viscosity-dependent mean-flow contributions, including corrections arising through the lower-order envelope evolution, yields a dissipative nonlocal term with the operator structure of the phenomenological nonlinear mean-flow damping correction. Its coefficient, however, is considerably smaller than those employed in earlier numerical studies. These conclusions apply specifically to the DDZ weak-viscosity reduction, which does not describe the full nonlinear rotational dynamics or dissipative processes such as wave breaking and turbulence.

The remainder of the paper is organized as follows. Sections 2 and 3 introduce the governing equations and multiple-scales framework. Section 4 establishes the lower-order relations required for the derivation of the complete fifth-order equation in Section 5, where numerical experiments also demonstrate that fifth-order corrections can significantly influence strong nonlinear focusing events.  Section 6 derives the  sixth-order viscous correction to the leading nonlocal mean-flow term and discusses the limitations of the DDZ formulation. Section 7 presents the conclusions.

\section{Background and Governing Equations}
We consider two-dimensional free-surface gravity waves in an incompressible, weakly viscous fluid of infinite depth. Let $x$ denote the horizontal coordinate, $z$ the vertical coordinate directed upward, $z=\eta(x,t)$ the free surface, and 
$\mathbf v = (u(x,z,t),w(x,z,t))$ the fluid velocity. Surface tension and viscous stresses from the air are neglected, and the atmospheric pressure $p_0$ is constant. The underlying viscous
free boundary problem is governed by the incompressible Navier-Stokes  equations \cite{J1997},
\bea
\mbox{Incompressibility} && \nabla\cdot \mathbf v = 0,\qquad -\infty<z<\eta(x,t), \nonumber\\ 
\mbox{Conservation of momentum} && \mathbf v_t + \left(\mathbf v\cdot\nabla\right)\mathbf v = -\frac{1}{\rho}\nabla p + \bar\nu\Delta \mathbf v + \mathbf g,
\qquad -\infty<z<\eta(x,t), \label{2.1}\\
 \mbox{Kinematic BC} && \eta_t + u \eta_x = w \qquad \mbox{at $z = \eta$},\nonumber\\
 \mbox{Dynamic BC} && -\left(p - p_0\right)\mathbf n + \underline{\underline{\mathbf\tau}}\cdot\mathbf n = 0 \quad\mbox{at $z = \eta$},\nonumber\\
 \mbox{Deep-water decay condition} &&|\mathbf v| \rightarrow 0 \qquad \mbox{as $z\rightarrow -\infty$}.\nonumber
\eea
Here $p(x,z,t)$ is the pressure, $\rho$ is the fluid density, $\bar\nu$ is the kinematic viscosity, $\mathbf g = (0,-g)$, and $\nabla=(\partial_x,\partial_z)$.
The vector $\mathbf n$ is the normal to the free surface and $\underline{\underline{\mathbf\tau}}$ is the viscous stress tensor.
The full viscous flow is not assumed to be irrotational. In the inviscid formulation introduced below, the velocity is represented by a potential. In the
Dias, Dyachenko, and Zakharov (DDZ) weak-viscosity reduction,
 the flow in the fluid interior is represented by a potential, while the leading effects of a small rotational component near the free surface are incorporated through modified boundary conditions  \cite{DDZ2008}.

\subsection{Inviscid Potential-Flow Formulation}
For inviscid,  irrotational flow, the velocity field is represented by a potential
 \(\phi(x,z,t)\), with  
$\mathbf{v}  = \nabla\phi$.
Neglecting viscosity  and integrating the momentum equation, the governing equations can be written as
\bea
\mbox{Laplace's equation} && \phi_{xx}+\phi_{zz}=0,\qquad -\infty<z<\eta(x,t),\nonumber\\
\mbox{Bernoulli equation} && \phi_t+\frac12|\nabla\phi|^2+g\eta=0,\qquad z=\eta(x,t),\nonumber\\
\mbox{Kinematic boundary condition} && \eta_t+\eta_x\phi_x=\phi_z,\qquad z=\eta(x,t),\nonumber\\
\mbox{Decay with depth} && |\nabla\phi|\rightarrow0,\qquad z\rightarrow-\infty.\nonumber 
\eea
These equations constitute the classical potential-flow formulation of the free-surface Euler equations and provide the inviscid basis for the weakly viscous reduction introduced next \cite{L1945}.

\subsection{Weakly Viscous Free-Surface Equations}

Dias, Dyachenko, and Zakharov showed that weak viscous effects can be incorporated through modified free surface boundary conditions while retaining a potential-flow description in the fluid interior \cite{DDZ2008}. Using a Helmholtz decomposition, they write the full velocity as the sum of  potential and rotational components,
\be
\mathbf v = \nabla \phi + \nabla\times \boldsymbol{\mathcal A}.
\label{2.2}
\ee
For two-dimensional flow in the $x$-$z$ plane, the vector potential may be taken to have only a transverse component,  $\boldsymbol{\mathcal A} = (0, \mathcal A(x,z,t),0)$, so that the rotational velocity in the $x$-$z$ plane is
$(-\mathcal A_z, \mathcal A_x)$.
The potential component is harmonic in the fluid interior, whereas the rotational component accounts for the vorticity required by the viscous free-surface conditions.

For a carrier mode with wavenumber $k$ and frequency $\omega$, the DDZ reduction
assumes $\frac{\bar\nu k^2}{|\omega|} << 1$.
This condition requires  the viscous damping rate to be small relative to the carrier frequency. Equivalently, the rotational motion is confined to a surface layer that is thin compared with the carrier wavelength. The rotational component is therefore asymptotically small  and may be eliminated to leading order, while its influence is retained in the free-surface boundary conditions.

Applying the Helmholtz decomposition to the linearized Navier-Stokes equations, DDZ obtain
\[
\mathcal A_x = 2\bar \nu \eta_{xx},
\qquad 
p = p_0 + 2\rho\bar\nu\left(\phi_{zz} + \mathcal A_{xz}\right).
\]
Since the rotational correction is already first order in $\bar\nu$,
its contribution through $\bar\nu \mathcal A_{xz}$ is of higher order in viscosity and is neglected in the DDZ approximation. The retained terms produce the viscous corrections $-2\bar{\nu}\phi_{zz}$ and $2\bar{\nu}\eta_{xx}$ in  the dynamic and kinematic boundary conditions, respectively.

DDZ  propose that these leading corrections retain the same differential form on a weakly nonlinear, small-slope free surface.
We adopt the resulting quasi-potential system:
\bea
\phi_{xx}+\phi_{zz}
&=&
0,
\qquad
-\infty<z<\eta(x,t),
\label{2.3}
\\
\phi_t
+\frac{1}{2}|\nabla\phi|^2
+g\eta
&=&
-2\bar{\nu}\phi_{zz},
\qquad
z=\eta(x,t),
\label{2.4}
\\
\eta_t+\eta_x\phi_x
&=&
\phi_z+2\bar{\nu}\eta_{xx},
\qquad
z=\eta(x,t).
\label{2.5}\\
|\nabla\phi| & \rightarrow & 0,\qquad z\rightarrow-\infty.\label{2.6}
\eea

This is the weakly viscous system employed in \cite{CG2016} to derive the viscous Dysthe equation.

In Section 3, the Bernoulli and kinematic conditions  \rf{2.4} - \rf{2.5} are Taylor-expanded about $z=0$, with all derivatives of $\phi$
taken before evaluation at $z=\eta(x,t)$.

\section{Multiple-Scales Formulation}

The rapid oscillations of the carrier wave are represented by the phase
\begin{equation}
\theta=\omega t-kx,
\label{3.1}
\end{equation}
where $\omega^2=gk$ is the deep-water dispersion relation.
The envelope evolves on the slow  variables
\begin{equation}
X=\epsilon x,
\qquad
Z=\epsilon z,
\qquad
T=\epsilon t.
\label{3.2}
\end{equation}
Throughout the asymptotic analysis, we adopt the weak-viscosity scaling
$
\bar{\nu}
=
\epsilon^{2}\nu,
$
where $\epsilon\ll1$ is the characteristic wave steepness and \(\nu=\mathcal O(1)\). Following Carter and Govan \cite{CG2016}, this  places the leading  viscous damping at nonlinear Schr\"odinger order.
The present calculation is  organized as a temporal-evolution equation rather than the spatial-evolution form used in their final nondimensionalization.

The analysis is carried out in the dimensional slow variables of the DDZ/Carter-Govan hierarchy. In addition to deriving the complete fifth-order envelope equation, we investigate whether higher-order viscous interactions within this framework generate the prescribed nonlinear mean-flow damping correction.

\subsection{Harmonic Expansions}

The free-surface elevation and the velocity potential are expanded as
\begin{align}
\eta
&=
\epsilon Be^{i\theta}
+\epsilon^2B_2e^{2i\theta}
+\epsilon^3\left(
\bar{\eta}
+B_3e^{3i\theta}
\right)
+\epsilon^4B_4e^{4i\theta}
+\cdots
+\mathrm{c.c.},
\label{3.3}
\\
\phi
&=
\epsilon Ae^{kz+i\theta}
+\epsilon^2
\left(
\bar{\phi}
+A_2e^{2(kz+i\theta)}
\right)
+\epsilon^3A_3e^{3(kz+i\theta)}
+\epsilon^4A_4e^{4(kz+i\theta)}
+\cdots
+\mathrm{c.c.}.
\label{3.4}
\end{align}
Here \(A(X,Z,T)\) and \(B(X,T)\) are the first-harmonic amplitudes of the velocity potential and free-surface elevation, respectively. The zero-harmonic quantities  \(\bar{\phi}(X,Z,T)\) and \(\bar{\eta}(X,T)\) represent the induced mean flow and mean free-surface displacement, while \(A_n\) and \(B_n\) denote the higher harmonic amplitudes.

The factors \(e^{nkz}\) provide the leading exponential decay of the oscillatory harmonics with depth. The slow \(Z\)-dependence  of their amplitudes accounts for  modulation corrections required by Laplace's equation. The mean-flow potential \(\bar{\phi}\) has no rapidly varying vertical exponential factor and instead satisfies a separate slow-scale Laplace problem in the lower half-plane.

Substitution of the expansions into Laplace's equation and the Taylor-expanded free-surface boundary conditions produces a hierarchy of boundary-value problems at each order
\begin{equation}
\mathcal O(\epsilon^m e^{in\theta}).\label{3.5}
\end{equation}

At each perturbation order, the nonresonant higher harmonics are determined from boundary-value problems, the zero harmonic determines the induced mean flow, and the first harmonic satisfies a solvability condition that  yields the corresponding envelope evolution equation.

\subsection{Taylor Expansion of the Free-Surface Boundary Conditions}

The free-surface boundary conditions are imposed on the unknown surface
\(
z=\eta(x,t)
\)
and then Taylor expanded about the fixed boundary \(z=0\), according to
\begin{equation}
F(x,\eta,t)
=
F(x,0,t)
+\eta F_z(x,0,t)
+\frac12\eta^2F_{zz}(x,0,t)
+\cdots,
\label{eq:surface-Taylor}
\end{equation}
where all derivatives are evaluated at \(z=0\).

\subsubsection{Taylor Expansion of the Kinematic Boundary Condition}
\label{subsubsec:Taylor-kinematic}

Applying \eqref{eq:surface-Taylor} to the kinematic boundary condition \rf{2.5}
gives:
\begin{flalign}
\mathcal K(x,\eta,t)
&=\mathcal K+\eta\mathcal K_z
+\frac{\eta^2}{2}\mathcal K_{zz}+\cdots
\notag\\
&=\eta_t-\left(\phi_z+\eta\phi_{zz}
+\tfrac{\eta^2}{2}\phi_{zzz}+\cdots\right)
+\eta_x\left(\phi_x+\eta\phi_{xz}
+\tfrac{\eta^2}{2}\phi_{xzz}+\cdots\right)
-2\bar\nu\eta_{xx}=0. &&
\label{3.8}
\end{flalign}

\subsubsection{Taylor Expansion of the Bernoulli Equation}
\label{subsubsec:Taylor-Bernoulli}

Similarly, applying the Taylor expansion \eqref{eq:surface-Taylor} to the Bernoulli boundary condition \rf{2.4}, we obtain
\begin{flalign}
\mathcal B(x,\eta,t)
&=\mathcal B+\eta\mathcal B_z
+\frac{\eta^2}{2}\mathcal B_{zz}+\cdots
\notag\\
&=g\eta+\left(
\phi_t+\eta\phi_{tz}
+\tfrac{\eta^2}{2}\phi_{tzz}+\cdots
\right) + \frac12\left[
(\phi_x^2+\phi_z^2)
+\eta\partial_z(\phi_x^2+\phi_z^2)
+\tfrac{\eta^2}{2}\partial_z^2
(\phi_x^2+\phi_z^2)+\cdots
\right]
\notag\\
&\quad+2\bar\nu\left(
\phi_{zz}+\eta\phi_{zzz}
+\tfrac{\eta^2}{2}\phi_{zzzz}+\cdots
\right)=0. &&
\label{3.10}
\end{flalign}

For the fifth-order calculation, the $\phi_z$ and $\phi_t$ series are
retained through $\eta^4$, the series multiplying $\eta_x$ and the
kinetic term through $\eta^3$, and the viscous Bernoulli term through
$\eta^2$. 

\section{Weakly Viscous Perturbation Analysis Through Dysthe Order}

Through fourth order, the expansion of the kinematic and Bernoulli conditions recovers the weakly viscous Dysthe equation of Carter and Govan and determines the lower-order harmonic corrections required for the fifth-order calculation in Section 5.

We expand the harmonic amplitudes and
the induced mean-flow potential as
\begin{flalign}
A_n &= A_n^{(0)}
+\epsilon A_n^{(1)}
+\epsilon^2A_n^{(2)}
+\cdots,\qquad
B_n =
B_n^{(0)}
+\epsilon B_n^{(1)}
+\epsilon^2B_n^{(2)}
+\cdots,
\label{4.1}\\
\bar{\phi} &= \bar{\phi}^{(0)}
+\epsilon\bar{\phi}^{(1)}
+\epsilon^2\bar{\phi}^{(2)}
+\cdots,
\label{4.2}
\end{flalign}
where 
$A_1^{(0)}=A$ and 
$B_1^{(0)}=B$.

\subsection{Lower-Order Asymptotics}
The leading-order first harmonic problem gives  the relation between the leading free-surface and potential amplitudes,
\begin{equation}
  B = -\frac{ik}{\omega}A. \label{4.3}
\end{equation}

At the next order, Laplace's equation gives $A_Z = i A_X$, while the resonant
first-harmonic problem  gives the transport equation
\begin{equation}
  A_T+ \frac{\omega}{2k}A_X =0.
  \label{transport}
\end{equation}

The leading  second- and third-harmonic problems give
\begin{equation}
A_2^{(0)} =0,\qquad
B_2^{(0)} = kB^2,
\label{4.5}
\end{equation}
and 
\begin{equation}
A_3^{(0)} =0, \qquad
B_3^{(0)} = \frac{3}{2} k^2B^3  =  \frac{3i k^5}{2 \omega^3}A^3.
\label{4.6}
\end{equation}

 The  third-order zero harmonic determines the leading induced mean flow:
\begin{equation}
\bar{\phi}_Z^{(0)}
=
\frac{2k^2}{\omega}
\left(|A|^2\right)_X,
\qquad
Z=0,
\label{4.7}
\end{equation}
with
\begin{equation}
\bar{\phi}_{XX}^{(0)}+\bar{\phi}_{ZZ}^{(0)}
 =0,
\qquad
Z<0,
\label{4.8}
\end{equation}
with
$
\nabla\bar{\phi}^{(0)}
\longrightarrow0$ as
$
Z\longrightarrow-\infty$. The corresponding mean Bernoulli condition gives $\bar\eta^{(0)}=-\bar\phi_T^{(0)}/g$. 

At \(\mathcal O(\epsilon^3e^{i\theta})\), the  first harmonic solvability condition determines the NLS-order envelope equation
\[
2i\omega\left(A_T+\frac{\omega}{2k}A_X\right)
+\epsilon F_3=0,
\]
where
\begin{equation}
F_3 = \left(\frac{\omega}{2k}\right)^2A_{XX}
+4k^4|A|^2A
+4i\nu k^2\omega A.
\label{F3}
\end{equation}

\subsection {The Weakly Viscous Dysthe Equation}
At fourth order, the leading induced mean flow couples to the resonant first harmonic, producing the characteristic nonlocal interaction term of Dysthe theory.
Throughout this work, we adopt the Hilbert-transform convention of Ablowitz et al. \cite{A2011, AHHS2001},
\[
\mathcal Hf=\frac{1}{\pi}\operatorname{PV}
\int_{\mathbb R}\frac{f(\xi)}{\xi-X},d\xi,
\qquad
\widehat{\mathcal H[f]}(\kappa)
=i\operatorname{sgn}(\kappa)\hat f(\kappa).
\]
Solving  \rf{4.7} -\rf{4.8} using the harmonic mean-flow relation
$\bar{\phi}^{(0)}_X=\mathcal H[\bar{\phi}^{(0)}_Z]$ yields
\begin{equation}
  \bar{\phi}_X^{(0)} = \frac{2k^2}{\omega} \mathcal{H} \!\left[ \left(|A|^2\right)_X \right], \qquad Z=0. \label{4.10}
\end{equation}

The fourth-order first-harmonic solvability condition, combined with the lower-order evolution, yields
\be
F_4= -\frac{i\omega^2}{8k^3}A_{XXX}
+12ik^3|A|^2A_X
-2ik^3A^2A_X^*
+2k\omega A\bar\phi_X^{(0)}
-8k\omega\nu A_X.
\label{F4}
\ee

Together with $F_3$ from \rf{F3}, the envelope equation through Dysthe order is
\[
2i\omega\left(A_T+\frac{\omega}{2k}A_X\right)
+\epsilon F_3+\epsilon^2F_4=0.
\]
This is the dimensional temporal-evolution form of the Carter--Govan viscous Dysthe equation for the potential envelope, with the leading mean-flow interaction
$2k\omega A\bar\phi_X^{(0)}=4k^3A \mathcal{H}[(|A|^2)_X]$.

\subsection{Additional Lower-Order Harmonic Relations}
\label{subsec:additional-harmonics}

The fifth-order envelope calculation requires the following additional harmonic corrections obtained through fourth order.

The first-harmonic relations at
$O(\epsilon^2 e^{i\theta})$ and $O(\epsilon^3 e^{i\theta})$ are
\begin{equation}
\begin{aligned}
A_1^{(1)} &= 0,
&\qquad
B_1^{(1)} &= \frac{1}{2\omega}A_X,
\\
A_1^{(2)} &= 0,
&\qquad
B_1^{(2)} &=
-\frac{i}{8k\omega}A_{XX}
-\frac{ik^5}{2\omega^3}|A|^2A.
\end{aligned}
\label{eq:fundamental-corrections}
\end{equation}

The second-harmonic problem at $O(\epsilon^3 e^{2i\theta})$ gives
\begin{equation}
A_2^{(1)}=0,
\qquad
B_2^{(1)}=-\frac{2ik}{g}AA_X.
\label{eq:second-harmonic-first-correction}
\end{equation}

At $O(\epsilon^4 e^{2i\theta})$, the coupled kinematic and Bernoulli
conditions give
\begin{equation}
\begin{aligned}
A_2^{(2)}
&=
\frac{2\nu k^4}{\omega^2}A^2
-\frac{4ik^6}{\omega^3}|A|^2A^2,
\\[1mm]
B_2^{(2)}
&=
\frac{k}{4\omega^2}AA_{XX}
+\frac{3k}{4\omega^2}A_X^2
-\frac{4i\nu k^5}{\omega^3}A^2
-\frac{20k^7}{3\omega^4}|A|^2A^2.
\end{aligned}
\label{eq:second-harmonic-second-correction}
\end{equation}
 The potential correction
$A_2^{(2)}$ contributes to the fifth-order first-harmonic forcing through
its interaction with the conjugate fundamental. The corresponding
surface-elevation coefficient $B_2^{(2)}$ is included for free-surface
reconstruction and for calculations using the surface-elevation envelope.

For reconstruction through fourth order, the leading fourth-harmonic
coefficients are
\begin{equation}
A_4^{(0)}=0,
\qquad
B_4^{(0)}=\frac{8}{3}k^3B^4.
\label{eq:leading-fourth-harmonic}
\end{equation}
This fourth harmonic does not enter the fifth-order first-harmonic
solvability condition.

\section{Fifth-Order Extension}
\label{sec:fifth-order}

We first determine the correction to the induced mean flow required at fifth order and then derive the fifth-order envelope equation from the first-harmonic solvability condition.

\subsection{First Correction to the Induced Mean Flow}
\label{subsec:mean-flow-correction}

The first correction to the induced mean-flow potential is
determined from the zero-harmonic boundary conditions at
$O(\epsilon^4)$. The zero harmonic of the kinematic condition gives
\begin{equation}
\bar\eta_T^{(0)}-\bar\phi_Z^{(1)}
+\frac{3ik}{2\omega}J=0,
\label{eq:mean-kinematic-fourth}
\end{equation}
where 
$J=A^*A_{XX}-AA_{XX}^*
=2i\,\operatorname{Im}(A^*A_{XX}).$

The leading zero-harmonic Bernoulli condition gives
$\bar\eta^{(0)}=-\bar\phi_T^{(0)}/g$. Using the leading
transport equation \rf{transport} and the mean-flow relation \rf{4.10}, we obtain
\begin{equation}
\bar\phi_Z^{(1)}
=
-\frac{k}{2\omega}
\mathcal H\!\left[(|A|^2)_{XX}\right]
+\frac{3ik}{2\omega}J,
\qquad Z=0.
\label{eq:mean-flow-Neumann-correction}
\end{equation}
The derivation of $\bar\eta_T^{(0)}$ used to obtain \rf{eq:mean-flow-Neumann-correction} is provided in Appendix A. Since each coefficient $\bar\phi^{(j)}$ is harmonic for $Z< 0$ with its gradient vanishing as  
$Z\to -\infty$, the  nonzero Fourier modes have vertical dependence $(e^{|\kappa|Z})$.
Consequently,
\[
\widehat{\bar\phi_X^{(j)}}(\kappa,0)
=
i\,\operatorname{sgn}(\kappa)
\widehat{\bar\phi_Z^{(j)}}(\kappa,0),
\]
which, under the Hilbert-transform convention of
Section~4.2, gives
\begin{equation}
\bar\phi_X^{(j)}
=
\mathcal H[\bar\phi_Z^{(j)}],
\qquad Z=0.
\label{eq:mean_hilbert}
\end{equation}

Applying  \eqref{eq:mean_hilbert} with $j = 1$ to
\eqref{eq:mean-flow-Neumann-correction} gives
\begin{equation}
\bar\phi_X^{(1)}
=
\frac{k}{2\omega}(|A|^2)_{XX}
+\frac{3ik}{2\omega}\mathcal H[J],
\qquad Z=0.
\label{eq:mean-flow-horizontal-correction}
\end{equation}

\subsection{Complete Fifth-Order Envelope Equation}
The envelope equation through fifth order may be written as
\begin{equation}
2i\omega\left(A_T+\frac{\omega}{2k}A_X\right)
+\epsilon F_3+\epsilon^2F_4+\epsilon^3F_5=0,
\label{5.5}
\end{equation}
where $F_3$ and $F_4$ are given by \rf{F3} and \rf{F4}, respectively, and 
$F_5$ is determined by the fifth-order first-harmonic solvability condition.

To obtain $F_5$, we collect the
$O(\epsilon^5e^{i\theta})$ terms from the Taylor-expanded
kinematic and Bernoulli conditions, using the lower-order
harmonic and envelope evolution relations. 
The calculation requires, in particular, the
fourth-order surface correction $B_1^{(3)}$ given in \rf{app:B13} and the
second-harmonic correction $A_2^{(2)}$ in
\rf{eq:second-harmonic-second-correction}; the corresponding
coefficient $B_2^{(2)}$ cancels in the compatibility
condition. Eliminating the unknown surface correction \(B_1^{(4)}\) from the two boundary conditions yields the fifth-order compatibility relation
\rf{app:compatibility}.
The intermediate boundary-condition contributions and the resulting fifth-order forcing are detailed in Appendix B.

The mean-flow contributions are reduced using the relations
obtained in Sections 4.2 and 5.1. In particular, the leading
transport equation implies
\[
(|A|^2)_T=-\frac{\omega}{2k}(|A|^2)_X.
\]
Differentiating  \rf{4.7} and \rf{4.10} with respect to $T$
therefore gives, at leading order, 
\[
\bar\phi_{XT}^{(0)}
=-k\mathcal H\left[(|A|^2)_{XX}\right],
\qquad
\bar\phi_{ZT}^{(0)}
=-k(|A|^2)_{XX}.
\]

Laplace's equation and the leading mean-flow boundary
condition further give
\[
\bar\phi_{XX}^{(0)}
=\frac{2k^2}{\omega}
\mathcal H\left[(|A|^2)_{XX}\right],\qquad
\bar\phi_{ZZ}^{(0)}
=-\frac{2k^2}{\omega}
\mathcal H\left[(|A|^2)_{XX}\right],\qquad
\bar\phi_{XZ}^{(0)}
=\frac{2k^2}{\omega}(|A|^2)_{XX}.
\]
The leading mean Bernoulli relation also gives
$\bar\eta_X^{(0)}=-\bar\phi_{XT}^{(0)}/g$.

Substituting these identities and the  mean-flow
corrections \eqref{eq:mean-flow-Neumann-correction} and \eqref{eq:mean-flow-horizontal-correction}
into the fifth-order
solvability condition yields the complete 
fifth-order extension of the weakly viscous Dysthe equation, which we denote by vDysthe5:
\be
\begin{aligned}
& 2i\omega\left(A_T+\frac{\omega}{2k}A_X\right)
+\epsilon\left[
\frac{\omega^2}{4k^2}A_{XX}
+4k^4|A|^2A
+4i\nu k^2\omega A
\right]\\
&+\epsilon^2\left[
-\frac{i\omega^2}{8k^3}A_{XXX}
+12ik^3|A|^2A_X
-2ik^3A^2A_X^*
+4k^3 A\mathcal H\left[\left(|A|^2\right)_X\right]
-8k\omega\nu A_X
\right]\\
&+\epsilon^3\left[
-\frac{5\omega^2}{64k^4}A_{XXXX}
+2k^2A^2A_{XX}^*
-4k^2|A|^2A_{XX}
 +9k^2A|A_X|^2
 -\frac{13}{2}k^2A^*A_X^2
 +\frac{20k^8}{\omega^2}|A|^4A\right.
\\
&\left.  +\; ik^2A\mathcal H\left[\left(|A|^2\right)_{XX}\right]
 +4ik^2A_X\mathcal H\left[\left(|A|^2\right)_X\right]
+3ik^2A\mathcal H[J]
+\frac{2i\nu k^6}{\omega}|A|^2A
-4i\nu\omega A_{XX}
\right] = 0.
\end{aligned}\label{5.6}
\ee

We denote the inviscid limit ($\nu=0$)
of vDysthe5 by  Dysthe5.

In addition to higher-order dispersive, local nonlinear, and viscous corrections, vDysthe5 introduces three new nonlocal interactions that differ structurally from the leading Dysthe mean-flow term 
 $A\mathcal H\left[\left(|A|^2\right)_{X}\right]$. The three new nonlocal interactions are
\begin{equation}
A\mathcal H\left[\left(|A|^2\right)_{XX}\right],
\qquad
A_X\mathcal H\left[\left(|A|^2\right)_{X}\right],
\qquad
A\mathcal H[J].
\label{5.7}
\end{equation}

The first term involves the spatial curvature of the envelope intensity, while the second couples the envelope gradient to the leading nonlocal mean-flow response.  The third term involves gradients of the local phase current: letting  
$A=Re^{i\vartheta}$ gives
\(
J=A^*A_{XX}-AA_{XX}^*
=2i(R^2\vartheta_X)_X.
\)

Thus, the fifth-order corrections 
introduce new forms of nonlocal 
mean-flow feedback rather than merely modifying
the coefficient of the leading Dysthe interaction.

The explicit viscosity-dependent contributions in
\rf{5.6} arise from lower-order viscous corrections
and their nonlinear interactions. Terms proportional to
$\nu^2A$ cancel in the compatibility condition. None of the resulting nonlocal terms
contains an explicit factor of $\nu$. Consequently, the fifth-order  calculation excludes an indirect contribution proportional to
$i\nu A\mathcal H\left[\left(|A|^2\right)_{X}\right]$, establishing that the prescribed  mean-flow damping correction does not arise  at this order within the DDZ framework.

\subsection{Numerical Illustration of Fifth-Order Effects}
To illustrate the dynamical significance  of the combined fifth-order corrections, we compare numerical solutions of the nondimensional Dysthe (C.4) and Dysthe5 (C.2) equations  given in Appendix C. The equations are integrated using a Fourier pseudospectral method with threefold Fourier zero padding to evaluate nonlinear terms and fourth-order exponential time differencing \cite{CHQZ2006, CM2002}. The simulations use N=256 Fourier modes and time step $\Delta t=0.001$. Numerical convergence was checked by repeatedly doubling the Fourier resolution and halving the time step. For each model, the first focusing amplitudes computed with $N=256$ and $N=512$ Fourier modes agreed to within
$0.01\%$, with the time step halved in the refinement.

We consider two initial conditions with $\epsilon=0.10$, spatial period $L=4\sqrt{2}\pi$, and $\mu=2\pi/L$. 
The first initial condition is for a moderately steep modulated Stokes wave,
\be
u(x,0)=0.5[1+0.1\cos(\mu x)],
\label{5.8}
\ee
whose background has two unstable modes. As shown in Figure 1(a), the two models exhibit nearly identical growth and first focusing, with maximum amplitudes of $1.489$ and $1.485$ for Dysthe and Dysthe5, respectively, a difference of only $0.27\%$. Small differences emerge during the subsequent recurrence.

To examine the influence of fifth-order corrections in a regime of strong nonlinear focusing, we use a slight modification of the three-unstable-mode initial data considered by Islas and Schober \cite{IS2011}, approximating a nearly coalesced three-mode spatially periodic breather,
\be
u(x,0)=0.7\left[1+0.1\left(\cos\mu x +
  0.2\cos 2\mu(x-L/4) + 0.076\cos 3\mu(x-L/3)\right)\right].
\label{5.9}
\ee
In contrast to Figure~1(a), Figure~1(b) reveals a pronounced influence of the fifth-order corrections. The first focusing amplitude decreases from $2.360$ under Dysthe evolution to $2.186$ under Dysthe5, a reduction of $7.4\%$.
    Appreciable differences also emerge in the timing and amplitudes of subsequent focusing events.
\vspace{-96pt}
  \begin{figure}[hpt!]
  \centerline{
    \includegraphics[width=0.5\textwidth]{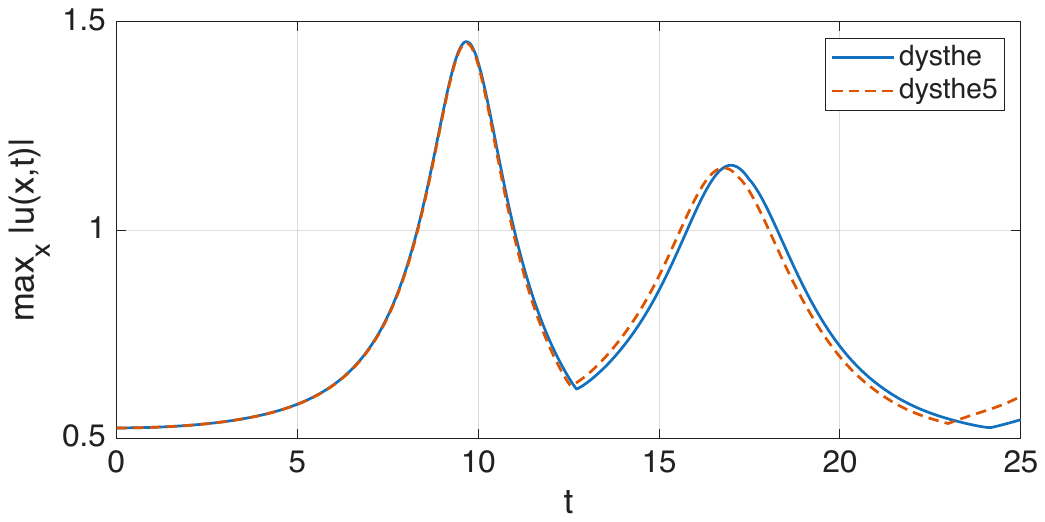}
    \hspace{15pt}\includegraphics[width=0.5\textwidth]{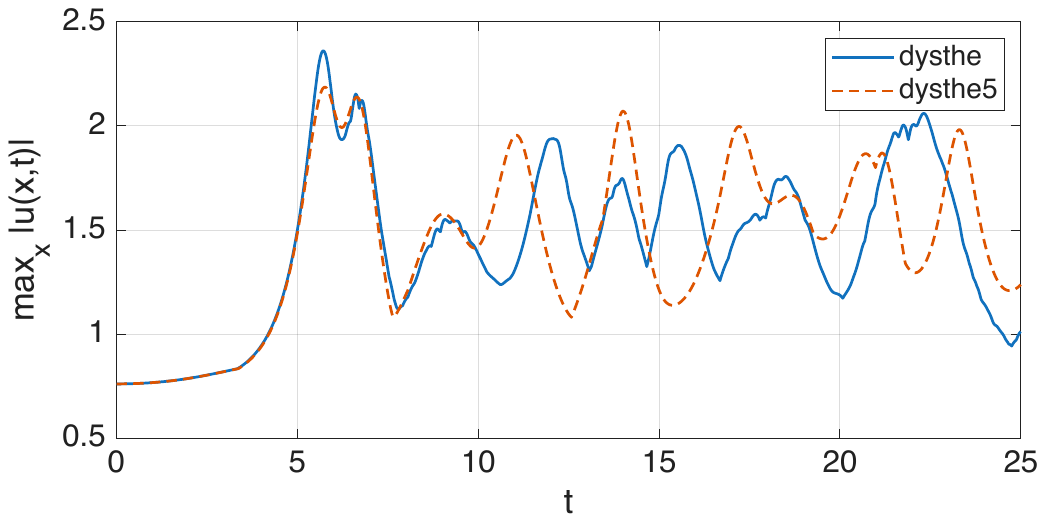}
  }
\vspace{-96pt}
  \caption{Temporal evolution of the maximum envelope amplitude $\max_x|u(x,t)|$ under  Dysthe (blue solid curve) and Dysthe5 (red dashed curve) evolution. (a) Moderate nonlinear focusing 
    initial data \rf{5.8}: the first focusing amplitudes differ by only $0.27\%$. (b) Strong nonlinear focusing initial data
    \rf{5.9}: Dysthe5 predicts a $7.4\%$ reduction in the first focusing amplitude, with appreciable differences in subsequent focusing events.}
  \end{figure}

Additional calculations varying the relative spatial shifts indicate that both the magnitude and direction of the change in first focusing amplitude depend on the initial phase configuration. These comparisons demonstrate that the combined fifth-order corrections may have little influence on moderate nonlinear focusing but can significantly alter strongly focused wave groups.

\section{Sixth-Order Viscous Correction to the Mean-Flow Interaction}
\label{sec:sixthorder}

Under the weak-viscosity scaling $\bar{\nu}=\epsilon^2\nu$,
direct viscous corrections to the fourth-order Dysthe mean-flow
interaction first enter at sixth order. Rather than deriving
the complete sixth-order envelope equation, we isolate the
viscosity-dependent contributions to the leading nonlocal
interaction, including those arising through the lower-order
evolution equations.

\subsection{Sixth-Order Mean-Flow Contribution}
\label{sec:sixthorder_meanflow}

In addition to the mean potential expansion \rf{4.2}, we expand
the mean surface displacement in (3.3) as
\begin{equation}
\bar{\eta}=\bar{\eta}^{(0)}
+\epsilon\bar{\eta}^{(1)}
+\epsilon^2\bar{\eta}^{(2)}+\cdots.
\label{eq:mean_surface_expansion6}
\end{equation}
Here $\left.f\right|_\nu$ denotes the contribution to $f$
linear in $\nu$.
For slow-time derivatives, we write
$f_T=(f_T)^{(0)}+\epsilon(f_T)^{(1)}+\cdots$,
where the superscript identifies the order of the
evolution contribution.

From the lower-order envelope equations \rf{transport} and \rf{F3},
\begin{equation}
(A_T)^{(0)}=-\frac{\omega}{2k}A_X,
\qquad
\left.(A_T)^{(1)}\right|_\nu=-2\nu k^2A.
\label{eq:viscous_evolution6}
\end{equation}
Consequently, the viscosity-dependent evolution of $|A|^2$ is
\[
\left.[(|A|^2)_T]^{(1)}\right|_\nu
=-4\nu k^2|A|^2.
\]
The leading mean potential depends linearly on 
$|A|^2$ by \rf{4.7}--\rf{4.8}. With $\bar{\eta}^{(0)}$ normalized to have zero spatial mean, the transport equation \rf{transport} and the leading mean Bernoulli
condition give  
\begin{equation}
\left.(\bar{\phi}^{(0)}_T)^{(1)}\right|_\nu
=-4\nu k^2\bar{\phi}^{(0)}
\qquad\text{and}\qquad
\bar{\eta}^{(0)}
=-\frac{1}{g}(\bar{\phi}^{(0)}_T)^{(0)}
=\frac{1}{2\omega}\bar{\phi}^{(0)}_X.
\label{eq:leading_mean_evolution6}
\end{equation}

In the fourth-order zero-harmonic Bernoulli condition,
the viscosity-dependent carrier contributions vanish since
$BA^*+B^*A=0$ by \rf{4.3}. The remaining terms give
\begin{equation}
g\left.\bar{\eta}^{(1)}\right|_\nu
+\left.(\bar{\phi}^{(0)}_T)^{(1)}\right|_\nu = 0
\qquad\text{and}\qquad
\left.\bar{\eta}^{(1)}\right|_\nu =
\frac{4\nu k^2}{g}\bar{\phi}^{(0)}.
\label{eq:viscous_mean_surface6}
\end{equation}

The viscosity-dependent second-harmonic corrections in
\rf{eq:second-harmonic-second-correction} first enter at fourth order and therefore cannot contribute to the zero harmonic before sixth order. Moreover, the explicit viscous term acting on the mean surface displacement in the kinematic condition is of seventh order. Since the first-harmonic surface correction
\rf{app:B13} contains no explicit viscosity dependence, the viscosity-dependent contributions to the fifth-order zero-harmonic kinematic condition arise through the evolution of the mean surface displacement.  Using
\eqref{eq:viscous_evolution6}--\eqref{eq:viscous_mean_surface6}, we obtain
\be
\begin{aligned}
\left.\bar{\phi}_Z^{(2)}\right|_\nu
&=\left.(\bar{\eta}_T^{(0)})^{(1)}\right|_\nu
-\frac{\omega}{2k}
\partial_X\left(\left.\bar{\eta}^{(1)}\right|_\nu\right)\\
&=-4\nu k^2\bar{\eta}^{(0)}
-\frac{2\nu k\omega}{g}\bar{\phi}_X^{(0)}\\
&=-\frac{4\nu k^2}{\omega}\bar{\phi}_X^{(0)}.
\end{aligned}
\label{6.5}
\ee

Applying \rf{eq:mean_hilbert}, with $j =2$ and $j = 0$, and using $\mathcal H^2=-1$ on zero-mean functions gives
\begin{equation}
\left.\bar{\phi}_X^{(2)}\right|_\nu
=-\frac{4\nu k^2}{\omega}\mathcal H[\bar{\phi}_X^{(0)}]
=\frac{4\nu k^2}{\omega}\bar{\phi}_Z^{(0)}.
\label{eq:viscous_mean_horizontal6}
\end{equation}

The sixth-order first-harmonic calculation also requires
the mean-dependent surface corrections obtained from \rf{app:B13}
and the fifth-order kinematic condition, respectively:
\begin{equation}
\left.B_1^{(3)}\right|_{\mathrm{mf}}
=-\frac{ik^2}{\omega}A\bar{\eta}^{(0)},
\qquad\text{and}\qquad
\left.B_1^{(4)}\right|_{\nu,\mathrm{mf}}
=-\frac{ik^2}{\omega}A
\left.\bar{\eta}^{(1)}\right|_\nu,
\label{eq:mean_surface_harmonics6}
\end{equation}
where the subscript $\mathrm{mf}$ identifies mean-dependent
contributions.

Collecting the viscosity-dependent mean-flow terms
proportional to $\epsilon^6e^{i\theta}$ in (3.7)--(3.8),
we eliminate $B_1^{(5)}$ using the compatibility
procedure in \rf{app:boundary-fifth}-\rf{app:compatibility}. This yields 
\begin{equation}
\left.F_6\right|_{\nu,\mathrm{mf}}
=-4i\nu\omega k^3A\bar{\eta}^{(0)}
+\frac{i\omega^2}{2}A\left.\bar{\eta}^{(1)}_X\right|_\nu
-4\nu k^3A\bar{\phi}^{(0)}_Z
+2k\omega A\left.\bar{\phi}^{(2)}_X\right|_\nu
+ik\omega A\left.\bar{\phi}^{(2)}_Z\right|_\nu,
\label{eq:mean_compatibility6}
\end{equation}
where $F_6$ denotes the coefficient of $\epsilon^4$
in the envelope equation. 

The contributions involving $\bar{\eta}^{(2)}$ cancel in the compatibility condition. The explicit viscous contributions involving $\bar{\eta}^{(0)}$ cancel against those arising from the viscosity-dependent carrier evolution.
The first term in (6.8) results from the viscosity-dependent evolution of $\bar{\eta}^{(0)}$ in the surface correction (6.7), while the second arises from the spatial variation of $\bar{\eta}^{(1)}|_\nu$. These two terms cancel by
\rf{eq:leading_mean_evolution6}-\rf{eq:viscous_mean_surface6}.

The terms involving $\bar{\phi}_Z^{(0)}$ and $\bar{\phi}_X^{(2)}|_\nu$ reduce to local nonlinear derivative terms by \rf{4.7} and (6.6).
Then, using \rf{6.5} and \rf{4.10},
the surviving nonlocal viscous contribution is
\begin{equation}
\left.F_6\right|_{\nu,\mathrm{nl}}
=ik\omega A\left.\bar{\phi}^{(2)}_Z\right|_\nu
=-4i\nu k^3A\bar{\phi}^{(0)}_X
=-\frac{8i\nu k^5}{\omega}
A\mathcal H\left[\left(|A|^2\right)_{X}\right].
\label{eq:nonlocal_viscous_correction6}
\end{equation}

Applying the nondimensionalization (C.1), the sixth-order
nonlocal viscous contribution
$\epsilon^4\left.F_6\right|_{\nu,\mathrm{nl}}$
becomes
\begin{equation}
-i\epsilon^3\beta\,u\mathcal H\left[\left(|u|^2\right)_{x}\right],
\qquad
\beta=\frac{4\nu k^2}{\omega}.
\label{eq:nondim_viscous_correction6}
\end{equation}
This contribution has the operator structure
of the phenomenological nonlinear mean-flow damping term
discussed in Section 1. Its coefficient, however, is
considerably smaller than those employed in earlier
numerical studies.
\subsection{Interpretation and Scope of the DDZ Weak Viscosity Reduction}

The fifth- and sixth-order results should be interpreted within the DDZ
weak-viscosity reduction (Section 2.2), which retains only the leading
influence of near-surface rotational motion through modified boundary
conditions. The higher-order contributions derived here are therefore
restricted to the nonlinear interactions retained in this formulation.

This restriction is important when comparing the DDZ
model with formulations that retain additional rotational
effects. Eeltink et al.\ compared several descriptions
of viscous free-surface flow and examined the roles of
rotational surface velocity and rotational pressure in
potential-flow closures \cite{EABK2020}. They found that selected
nonlinear vortical contributions to the free-surface
boundary conditions cancel through $O(\epsilon^4)$,
leaving the viscous Dysthe equation unchanged.
Their analysis does not determine whether this cancellation
persists at fifth or sixth order. Extending such a
formulation beyond Dysthe order would therefore provide
a natural test of whether additional rotational effects
modify either the fifth-order mean-flow interaction or
the sixth-order nonlinear mean-flow damping correction
derived here.

The DDZ reduction also does not resolve dissipative
processes such as intermittent wave breaking and the
associated turbulence, either of which could alter the
induced mean-flow response. Such effects lie outside
the scope of the present asymptotic formulation.

\section{Conclusions}
We have extended the DDZ/Carter-Govan weak-viscosity analysis beyond Dysthe order to derive the complete fifth-order envelope equation, vDysthe5. The calculation determines the first correction to the induced mean flow and its coupling to the carrier, yielding new derivative-dependent nonlocal interactions involving intensity curvature, envelope gradients, and phase-current effects, together with higher-order dispersive, nonlinear, and viscous corrections.

Numerical comparisons between the Dysthe equation and the inviscid limit of vDysthe5 (Dysthe5) illustrate the dynamical significance of the combined fifth-order corrections. The first focusing amplitudes differ by only $0.27\%$ in the moderately focusing example, whereas Dysthe5 predicts a $7.4\%$ reduction in the amplitude in the strongly focusing example.
 Additional calculations indicate that both the magnitude and direction of the change in first focusing amplitude depend on the initial phase configuration.

Within the DDZ framework, the fifth-order analysis also establishes that indirect viscous interactions do not generate the prescribed complex mean-flow damping correction. At sixth order, a targeted calculation  yields a dissipative nonlocal contribution with the same operator structure as the phenomenological nonlinear mean-flow damping term.  The coefficient obtained under the weak-viscosity scaling is considerably smaller than those employed in earlier numerical studies.  Whether additional rotational effects modify these higher-order mean-flow interactions remains an open question.

\appendix
\section{Supplementary Lower-Order Calculations}
\label{app:lower-order}

We provide two intermediate calculations needed for the
fifth-order solvability condition. The expansions are
obtained from the original DDZ boundary conditions
using the harmonic relations in Section 4.

\noindent{\bf Fourth-order second harmonic.}
Collecting the $O(\epsilon^4e^{2i\theta})$ terms
in the kinematic and Bernoulli conditions gives
\begin{align}
2i\omega B_2^{(2)}-2kA_2^{(2)}
+\mathcal R_{K,2}&=0, \nonumber\\
2i\omega A_2^{(2)}+gB_2^{(2)}
+\mathcal R_{B,2}&=0,
\label{app:second-harmonic}
\end{align}
where, after substitution of the lower-order
harmonic and NLS evolution relations,
\begin{align*}
\mathcal R_{K,2}={}&
-\frac{4\nu k^5}{\omega^2}A^2
+\frac{16ik^7}{3\omega^3}|A|^2A^2
-\frac{ik}{2\omega}AA_{XX}
-\frac{3ik}{2\omega}A_X^2,\\
\mathcal R_{B,2}={}&
-\frac{4k^6}{3\omega^2}|A|^2A^2
-\frac14 AA_{XX}
-\frac34 A_X^2.
\end{align*}

Eliminating $B_2^{(2)}$ and using
$\omega^2=gk$ gives
\[
A_2^{(2)}
=\frac{2i\omega\mathcal R_{B,2}
-g\mathcal R_{K,2}}{2\omega^2}
=\frac{2\nu k^4}{\omega^2}A^2
-\frac{4ik^6}{\omega^3}|A|^2A^2.
\]
The contributions proportional to $AA_{XX}$
and $A_X^2$ cancel. Substitution into either
boundary condition determines $B_2^{(2)}$
and recovers the coefficients in \rf{eq:second-harmonic-second-correction}.

\noindent{\bf First correction to the induced mean flow.}
The leading mean Bernoulli
condition gives
$\bar\eta^{(0)}=-\bar\phi_T^{(0)}/g$.
Using the transport relation
$(|A|^2)_T=-(\omega/2k)(|A|^2)_X$ and the leading
mean-flow relation \rf{4.10}, the
nonzero Fourier modes satisfy
\[
\bar\phi_{TT}^{(0)}
=\frac{\omega^2}{4k^2}\bar\phi_{XX}^{(0)}
=\frac{\omega}{2}\mathcal H[(|A|^2)_{XX}].
\]
Consequently,
\[
\bar\eta_T^{(0)}
=-\frac{1}{g}\bar\phi_{TT}^{(0)}
=-\frac{k}{2\omega}\mathcal H[(|A|^2)_{XX}].
\]
Substitution into the fourth-order zero-harmonic
kinematic condition \eqref{eq:mean-kinematic-fourth} yields
the mean-flow correction \eqref{eq:mean-flow-Neumann-correction}.

\section{Fifth-Order First-Harmonic Solvability Calculation}
\label{app:fifth-order}

We provide the intermediate relations leading to  $F_5$  in \rf{5.6}.

\noindent{\bf Fourth-order first-harmonic correction.}
The fifth-order calculation requires the surface-elevation
coefficient $B_1^{(3)}$. The fourth-order kinematic
condition and the lower-order envelope equations give
\begin{equation}
B_1^{(3)}=-\frac{1}{16k^2\omega}A_{XXX}
+\frac{3k^4}{2\omega^3}|A|^2A_X
-\frac{k^4}{4\omega^3}A^2A_X^*
-\frac{ik^2}{\omega}A\bar\eta^{(0)}.
\label{app:B13}
\end{equation}
The explicit viscous contributions cancel after
the lower-order evolution equations are substituted.
Slow time derivatives are eliminated using
\[
A_T=-\frac{\omega}{2k}A_X
+\epsilon\frac{iF_3}{2\omega}
+\epsilon^2\frac{iF_4}{2\omega}
+\epsilon^3\mathcal E_5+O(\epsilon^4),
\]
where $\mathcal E_5$ denotes the unknown
fifth-order envelope evolution coefficient.

\noindent{\bf Fifth-order compatibility condition.}
Let $[\mathcal K]_{5,1}$ and $[\mathcal B]_{5,1}$
denote the coefficients of $\epsilon^5e^{i\theta}$
in the Taylor-expanded kinematic and Bernoulli
conditions. Separating the unknown fifth-order
surface correction $B_1^{(4)}$ and the evolution coefficient
$\mathcal E_5$, we obtain
\begin{align}
\frac{\omega^2}{k}[\mathcal K]_{5,1}
&=\frac{i\omega^3}{k}B_1^{(4)}
-i\omega\mathcal E_5+\mathcal R_K=0,
\nonumber\\
\omega[\mathcal B]_{5,1}
&=\frac{\omega^3}{k}B_1^{(4)}
+\omega\mathcal E_5+\mathcal R_B=0,
\label{app:boundary-fifth}
\end{align}
where $\mathcal R_K$ and $\mathcal R_B$ denote
the known fifth-order contributions (residuals) to the
kinematic and Bernoulli conditions, respectively.

Eliminating $B_1^{(4)}$ gives
\begin{equation}
2i\omega\mathcal E_5+i\mathcal R_B-\mathcal R_K=0.
\label{app:compatibility}
\end{equation}
Thus, the fifth-order contribution to the envelope
equation is
\[
F_5=i\mathcal R_B-\mathcal R_K.
\label{app:F5-compatibility}
\]

The residuals are obtained by collecting the linear,
quadratic, higher-order nonlinear, and viscous terms
in the Taylor-expanded boundary conditions, including
the required lower-order harmonic and envelope
evolution corrections.

To simplify the presentation of the fifth-order terms, define
\[
\begin{gathered}
D=\frac{\omega^2}{k^4}A_{XXXX},
\qquad
Q=\frac{k^8}{\omega^2}|A|^4A,\\
C_1=k^2A^2A_{XX}^*,\quad
C_2=k^2|A|^2A_{XX},\\
C_3=k^2AA_XA_X^*,\quad
C_4=k^2A^*A_X^2,\\
V_1=\frac{\nu k^6}{\omega}|A|^2A,
\qquad
V_2=\nu\omega A_{XX}.
\end{gathered}
\]
The coefficients in the two residuals, excluding
the induced mean-flow contributions, are
\begin{center}
\small
\begin{tabular}{c|ccc}
Term & $\mathcal R_K$ & $\mathcal R_B$
& $i\mathcal R_B-\mathcal R_K$\\
\hline
$D$   & $5/64$    & $0$       & $-5/64$\\
$C_1$ & $-21/16$  & $13i/16$  & $1/2$\\
$C_2$ & $23/8$    & $-3i/8$   & $-5/2$\\
$C_3$ & $-23/4$   & $-21i/4$  & $11$\\
$C_4$ & $29/8$    & $7i/8$    & $-9/2$\\
$Q$   & $-241/12$ & $i/12$    & $20$\\
$V_1$ & $-6i$     & $-4$      & $2i$\\
$V_2$ & $2i$      & $-2$      & $-4i$
\end{tabular}
\end{center}
Terms proportional to $\nu^2A$ cancel in the
compatibility condition.

The unreduced contribution is therefore
\begin{equation}
\begin{aligned}
F_5={}&-\frac{5}{64}D+\frac12C_1-\frac52C_2
+11C_3-\frac92C_4\\
&+20Q+2iV_1-4iV_2+\mathcal M,
\end{aligned}
\label{app:F5-unreduced}
\end{equation}
where $\mathcal M$ contains the mean-flow terms.

\noindent{\bf Mean-flow reduction.}
After eliminating the  mean-surface-displacement terms using the leading Bernoulli and
transport relations, the 
 mean-flow contribution is
\begin{equation}
\begin{aligned}
\mathcal M={}&
2k\omega A\bar\phi_X^{(1)}
+ik\omega A\bar\phi_Z^{(1)}\\
&-i\omega A\bar\phi_{ZZ}^{(0)}
-\frac{\omega}{2}A\bar\phi_{XZ}^{(0)}
-\frac{i\omega}{4}A\bar\phi_{XX}^{(0)}\\
&+2i\omega A_X\bar\phi_X^{(0)}
-\omega A_X\bar\phi_Z^{(0)},
\end{aligned}
\label{app:mean-unreduced}
\end{equation}
with all derivatives evaluated at $Z=0$.

Setting $I=|A|^2$ and
using  the mean-flow relations
\rf{4.7}, \rf{4.10}, \rf{eq:mean-flow-Neumann-correction}, and
\rf{eq:mean-flow-horizontal-correction}, together with the derivative identities in Section 5.2,
we obtain 
\begin{equation}
\begin{aligned}
\mathcal M={}&
-\frac{3k^2}{2}AJ-2k^2A_XI_X\\
&+ik^2A\mathcal H[I_{XX}]
+4ik^2A_X\mathcal H[I_X]
+3ik^2A\mathcal H[J].
\end{aligned}
\label{app:mean-reduced}
\end{equation}

Using
\[
AJ=|A|^2A_{XX}-A^2A_{XX}^*,
\qquad
A_XI_X=A^*A_X^2+AA_XA_X^*,
\]
the local mean-flow contributions change the
coefficients of $(C_1,C_2,C_3,C_4)$ in \rf{app:F5-unreduced} from
\newline $(1/2,-5/2,11,-9/2)$ to
$(2,-4,9,-13/2)$.

Combining these terms with the remaining 
nonlocal contributions in \eqref{app:mean-reduced}
yields the fifth-order contribution $F_5$ in 
\rf{5.6}.

\section{Nondimensional Inviscid Dysthe and Dysthe5 Equations}

We set $\nu=0$ in \rf{5.6} and introduce the scaling of Ablowitz et al. \cite{AHHS2001},
\[
x=-kX+\frac{\omega}{2}T,\qquad
t=\frac{\epsilon\omega}{8}T,\qquad
A(X,T)=\frac{\omega}{2\sqrt{2},k^2}u(x,t).
\tag{C.1}
\]
Using the Hilbert-transform convention $\widehat{\mathcal H f}(\kappa)=i \operatorname{sgn}(\kappa)\hat f(\kappa)$, then  $\mathcal H_X[f(x)]=-\mathcal H_xf$.

Substitution into \rf{5.6} yields the nondimensional fifth-order Dysthe equation (Dysthe5),
\[
iu_t+u_{xx}+2|u|^2u
+\epsilon D_4[u]+\epsilon^2D_5[u]=0,
\tag{C.2}
\]
where
\be
\begin{aligned}
D_4[u] &=
\frac{i}{2}u_{xxx}
-6i|u|^2u_x
+iu^2u_x^*
+2u\mathcal H[(|u|^2)_x],
\\
D_5[u] &=-\frac{5}{16}u_{xxxx}
+u^2u_{xx}^*
-2|u|^2u_{xx}
+\frac92u|u_x|^2-\frac{13}{4}u^*u_x^2
\\
&+\frac54|u|^4u\
-\frac{i}{2}u\mathcal H[(|u|^2)_{xx}]
-2iu_x\mathcal H[(|u|^2)_x]
+3u\mathcal H[j_x],
\end{aligned}
\tag{C.3}
\ee
with $j=\operatorname{Im}(u^*u_x)$.

Omitting the fifth-order contribution in (C.2) recovers the inviscid Dysthe equation,
\[
iu_t+u_{xx}+2|u|^2u+\epsilon D_4[u]=0.
\tag{C.4}
\]

\section*{Acknowledgements:} We gratefully acknowledge partial support for this research by the Simons Foundation through award \# 527565 (PI: C.M. Schober).

\bibliographystyle{plain}

\end{document}